\documentclass[a4paper,11pt]{article}
\usepackage{pos}
\usepackage{physics}
\usepackage{hepnames}
\newcommand{\aem}{\alpha_{\mathrm{em}}}
\newcommand{\nB}{n_{\mathrm{B}}}

\title{Photons and Dileptons in Heavy-Ion Collisions: Recent Theoretical Developments}

\author*[a]{Xiang-Yu Wu}
\affiliation[a]{Department of Physics, McGill University, 3600 University Street, Montreal, QC H3A 2T8, Canada}

\emailAdd{xiangyu.wu2@mail.mcgill.ca}

\abstract{
Photons and dileptons are emitted throughout the evolution of relativistic heavy-ion collisions and provide complementary access to the microscopic properties and space-time dynamics of QCD matter.
In this proceeding, selected recent theoretical developments in electromagnetic probes are reviewed.
We highlight minijet effects on photon and dilepton production, direct-photon multiplicity scaling, and uncertainties in the low-momentum prompt-photon baseline.
The use of intermediate-mass dileptons as a thermometer of the quark--gluon plasma is reviewed.
Finally, dilepton polarization is introduced as a complementary probe of pre-equilibrium dynamics.
}

\FullConference{13th International Conference on Hard and Electromagnetic Probes of High-Energy Nuclear Collisions (HardProbes2026)\\
21-26 June 2026\\
Nashville, Tennessee, USA\\}

\begin{document}
\maketitle

\section{Introduction}
Electromagnetic (EM) probes, such as photons and dileptons, provide access to the properties of the quark--gluon plasma (QGP) created in relativistic heavy-ion collisions. They are emitted throughout the space-time evolution of the medium. Since their interaction with the medium is governed by the electromagnetic coupling, $\alpha_{\rm EM} \ll \alpha_s$, they escape with negligible further interaction and carry the local information about the conditions at their production points.
Unlike soft hadronic observables, which primarily reflect conditions at later stages of the evolution, EM probes are also sensitive to the early stages of the collision.
However, measured spectra contain contributions from several sources integrated over the entire evolution, which complicates their interpretation. Therefore, a central challenge is to separate these sources and relate the thermal component to the properties of the emitting medium.

After photons from long-lived hadron decays are subtracted, the direct-photon spectrum contains prompt photons from initial hard scatterings, pre-equilibrium emission, thermal radiation, and jet--medium radiation.
At high $p_T$, prompt-photon production is usually calculated using perturbative QCD (pQCD) factorization. The predictions depend on the renormalization, factorization, and fragmentation scales. In particular, extrapolating these calculations to low $p_T$ introduces a significant uncertainty at RHIC Beam Energy Scan (BES) energies; see Sec.~\ref{sec:prompt-baseline}.
At intermediate $p_T$, photon spectra are sensitive to the evolving quark and gluon distributions during the pre-equilibrium stage, as the plasma approaches kinetic and chemical equilibrium. Thermal photons are emitted from both the QGP and the hadronic medium.
Jet--medium radiation includes medium-induced bremsstrahlung and conversion processes involving energetic partons.

Dileptons face the same challenge, with backgrounds from the cocktail of hadronic and heavy-flavor decays and from Drell--Yan production. Their invariant mass $M$ provides an additional degree of freedom that helps distinguish different sources. The low-mass thermal spectrum, $M\lesssim m_\phi$, is largely generated by hadronic radiation, with a dominant contribution from the in-medium $\rho$.
In the intermediate-mass region (IMR), $m_\phi\lesssim M\lesssim m_{J/\psi}$, the QGP is the main source of thermal dileptons at high collision energies, while four-pion radiation from the hadronic phase contributes appreciably at lower energies~\cite{vanHees:2007th,Wu:2026cih}.  
As in the photon case, pre-equilibrium dileptons also contribute in this mass range and probe the evolving quark abundance and momentum anisotropy~\cite{Coquet:2021lca}. 
The scaling of pre-equilibrium dilepton spectra has been studied within QCD kinetic theory~\cite{Garcia-Montero:2024lbl}. Furthermore, the thermal invariant-mass spectrum in this region is commonly used as a QGP thermometer; see Sec.~\ref{sec:dilepton-thermometry} and Refs.~\cite{Churchill:2023zkk,Churchill:2023vpt,Rapp:2014hha}.
Correlated heavy-flavor decays overlap with the thermal signal, and their contribution can be modified by heavy-quark energy loss~\cite{Zhang:2025kjr}.

A quantitative interpretation also requires a realistic description of the collision, together with emission rates appropriate to each stage. Microscopic transport approaches calculate radiation from the scatterings and decays included in their nonequilibrium dynamics. Examples include UrQMD~\cite{Dumitru:1998sd}, SMASH~\cite{Staudenmaier:2017vtq,Schafer:2019edr}, and PHSD~\cite{Linnyk:2011hz,Linnyk:2015tha}. Equilibrium in-medium rates can also be applied to coarse-grained transport output under a local-equilibrium approximation~\cite{Endres:2014zua}.
Macroscopic approaches include hydrodynamics-based multistage models, which integrate equilibrium emission rates over the fluid evolution and can include viscous corrections for small departures from equilibrium~\cite{Vujanovic:2013jpa,Paquet:2015lta}. Minijet back-reaction~\cite{Banerjee:2026hlm} and strong electromagnetic fields~\cite{Benoit:HP2026} can further modify the temperature and flow history of the medium, and hence its EM radiation.

In this proceeding, we review selected recent theoretical developments in EM probes. We focus on minijet effects on photon and dilepton production, the role of the prompt-photon baseline in interpreting direct-photon multiplicity scaling, intermediate-mass dileptons as a QGP thermometer, and dilepton polarization as a probe of pre-equilibrium dynamics. We also briefly review the effects of electromagnetic fields on photon production, the extraction of QGP radial flow from photon and dilepton spectra, and recent measurements of thermal dilepton elliptic flow. For more comprehensive reviews of electromagnetic probes in heavy-ion collisions, see Refs.~\cite{Gale:2025ome,Geurts:2022xmk,Bailhache:2025kwa,Rapp:1999ej}.

\section{From spectral functions to observed spectra}
\label{sec:rates}

For thermal radiation, the central quantity is the vector spectral function $\rho_V=2g_{\mu\nu}\operatorname{Im}G_R^{\mu\nu}$, where $G_R^{\mu\nu}$ is the retarded correlator of the electromagnetic current. It describes how QCD matter responds to an electromagnetic probe and encodes the microscopic properties of the QGP or hadronic matter. At leading order in $\aem$, the photon and dilepton emission rates in equilibrium are
\begin{equation}
 \begin{aligned}
 \omega_*\frac{\dd R_\gamma}{\dd^3\boldsymbol{k}_*}
 &=\frac{\aem}{4\pi^2}\,\nB(\omega_*;T)
 \rho_V(\omega_*,k_*;T,\mu_B)\big|_{\omega_*=k_*},\\
 \frac{\dd R_{\ell\bar\ell}}{\dd^4K_*}
 &=\frac{\aem^2}{6\pi^3M^2}\,L_\ell(M)\,\nB(\omega_*;T)
 \rho_V(\omega_*,k_*;T,\mu_B).
 \end{aligned}
 \label{eq:rates}
\end{equation}
Here $R$ is the number of photons or dileptons produced per unit space-time volume, $K^\mu=(\omega,\boldsymbol{k})$ is the photon or dilepton four-momentum with invariant mass $M^2=K^2$. Real photons have $M=0$, whereas dileptons have $M>0$. Stars denote the local rest frame of the fluid. $\nB$ is the Bose--Einstein factor and $L_\ell(M)=(1+2m_\ell^2/M^2)\sqrt{1-4m_\ell^2/M^2}$ is a kinematic phase-space
factor.
For the QGP, perturbative emission rates are available at next-to-leading order (NLO) for both photons~\cite{Ghiglieri:2013gia,Ghiglieri:2016tvj} and dileptons \cite{Churchill:2023zkk,Churchill:2023vpt,Jackson:2019yao}. Nonperturbative estimates of the thermal photon rate are also available from lattice QCD~\cite{Ali:2024xae}. In the hadronic phase, the rates are instead computed from hadronic many-body theory \cite{Rapp:1999us,vanHees:2007th,Turbide:2003si}.

The spectra are obtained by integrating these rates over the space-time evolution of the medium,
\begin{equation}
 \omega\frac{\dd N_\gamma}{\dd^3\boldsymbol{k}}
 =\int\!\dd^4x\;\omega_*\frac{\dd R_\gamma}{\dd^3\boldsymbol{k}_*},
 \qquad
 \frac{\dd N_{\ell\bar\ell}}{\dd^4K}
 =\int\!\dd^4x\;\frac{\dd R_{\ell\bar\ell}}{\dd^4K_*},
 \label{eq:yields}
\end{equation}
with $\omega_*(x)=K\cdot u(x)$ and $k_*(x)=\sqrt{\omega_*^2(x)-M^2}$. This procedure assumes that each fluid cell is close to local equilibrium, characterized by local $T(x)$, $\mu_B(x)$, and $u^\mu(x)$. Flow enters the equilibrium rates through $K\cdot u$: radial flow blue-shifts photon spectra but leaves the dilepton invariant mass unchanged. 
However, the success of viscous hydrodynamics in describing charged-hadron observables suggests that the medium is not exactly in local equilibrium.
In parallel with the development of NLO rates, viscous corrections have been calculated for LO emission rates. For the QGP, these rates can be formulated in kinetic theory in terms of the quark and gluon momentum distributions $f$.
Viscous corrections enter through $f=f_{\mathrm{eq}}+\delta f$, with $\delta f$ usually constructed to linear order in the shear-stress tensor $\pi^{\mu\nu}$ and bulk pressure $\Pi$ using the Grad 14-moment or Chapman--Enskog approximation~\cite{Paquet:2015lta,Vujanovic:2019yih,Vujanovic:2017psb}.
A recent study solved the Boltzmann equation in the relaxation-time approximation for a massless gas in Bjorken flow. The resulting distribution function was compared with the 14-moment approximation, and both were used to evaluate thermal photon emission rates in the forward-scattering approximation~\cite{deBrito:HP2026}.
However, the NLO emission rates are so far available only in local equilibrium, and their viscous corrections remain to be explored. 
Finally, jet--medium photon emission connects electromagnetic radiation with parton energy loss. Recent higher-twist calculations of photon emission from highly virtual quarks include both gluon and quark exchange with the medium, providing sensitivity to the medium's quark and gluon content~\cite{Kumar:2025egh}.

\section{Selected recent developments}
\label{sec:developments}
\subsection{Minijets}
\label{sec:minijets}
\begin{figure}[htb]
 \centering
 \includegraphics[width=0.47\linewidth]{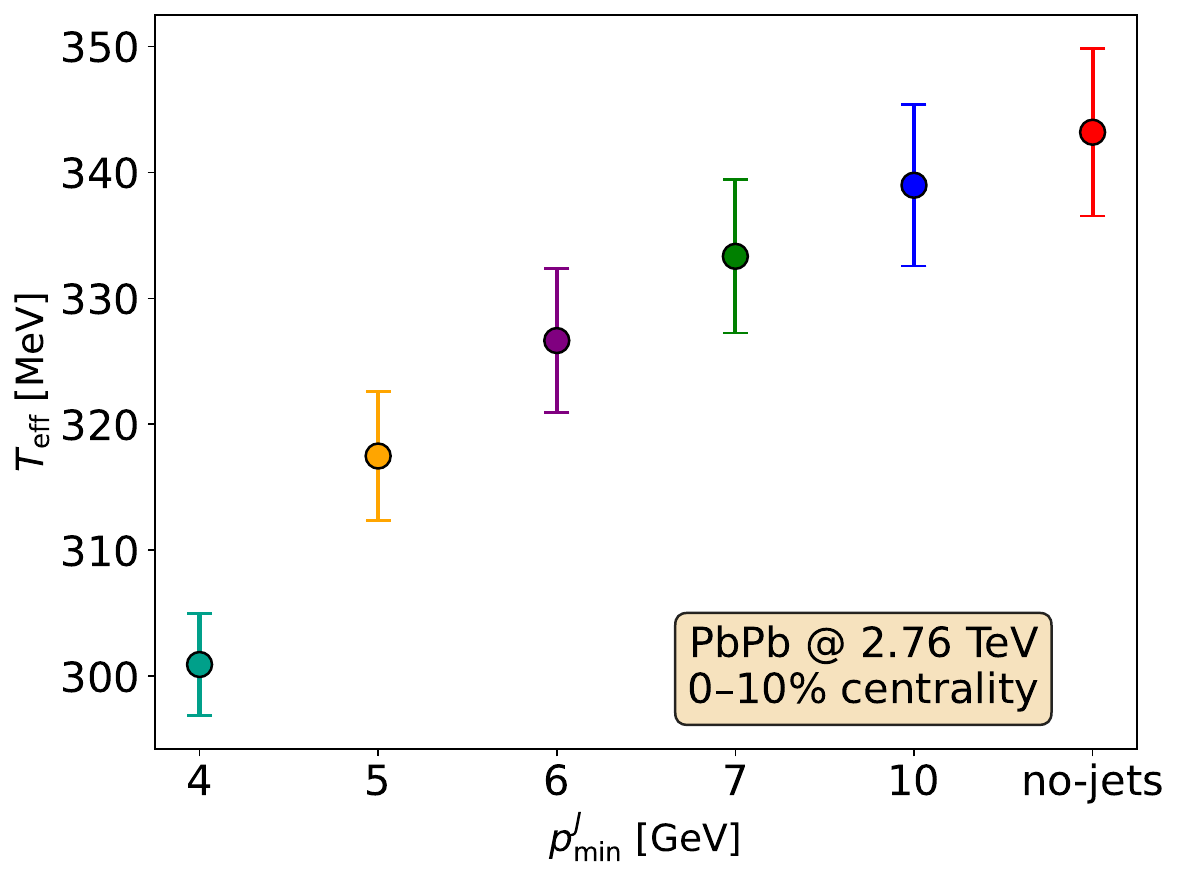}\hfill
 \includegraphics[width=0.49\linewidth]{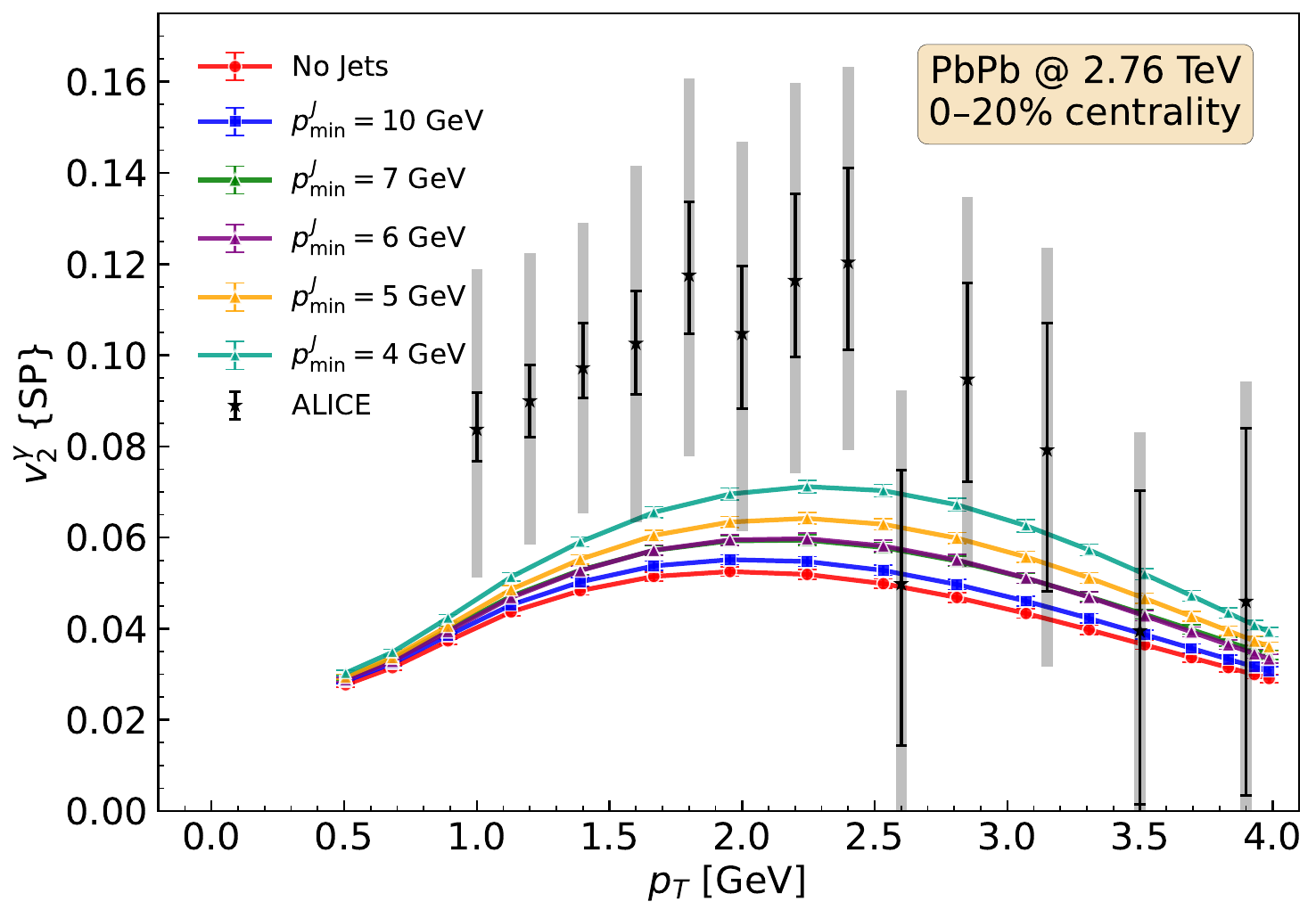}
\caption{Left: effective temperature extracted from the intermediate-mass dilepton spectrum in $0$--$10\%$ centrality. Right: direct-photon elliptic flow $v_2\{\mathrm{SP}\}$ versus $p_T$ in $0$--$20\%$ centrality, compared with ALICE data. Results are for Pb+Pb collisions at $\sqrt{s_{NN}}=2.76$~TeV with different minijet transverse-momentum thresholds $p^J_{\min}$ and a baseline without minijets~\cite{Banerjee:2026hlm}.}
 \label{fig:minijets}
\end{figure}
In conventional multistage simulations, the coupling between the soft and hard sectors is one-way: the hydrodynamic medium provides the temperature and flow fields in which hard partons lose energy, but the partons do not act back on the medium. In realistic collisions, the energy and momentum lost by jets are deposited into the QGP and modify its evolution. Minijets play a key role in this back-reaction, since they are produced more abundantly than high-$p_T$ jets and thermalize more slowly than the soft sector. 
A concurrent minijet--hydrodynamics framework has recently been developed, in which minijets are generated with a minimum transverse-momentum scale $p^J_{\min}$ for the initial hard scatterings~\cite{Pablos:2022piv}. The energy and momentum they deposit in the medium enter the fluid equations through a source term, $\nabla_\mu T^{\mu\nu}=J^\nu$.
As the minijets lose energy, they heat the medium locally and generate wakes in the fluid, making the QGP more inhomogeneous. 
The different minijet scenarios can give similar charged-hadron multiplicities and elliptic flow.
In contrast, photons and dileptons are sensitive to the early evolution of the medium and may distinguish between these minijet scenarios.

Reference~\cite{Banerjee:2026hlm} studied the effects of minijets on photon and dilepton production in Pb+Pb collisions at $\sqrt{s_{NN}}=2.76$~TeV. After retuning to charged-hadron data, more minijets lead to a cooler early medium. The effective temperature extracted from intermediate-mass dileptons decreases from about 345~MeV without minijets to about 300~MeV for $p^J_{\min}=4$~GeV (Fig.~\ref{fig:minijets}, left). The direct-photon $v_2$ instead increases with more minijets, reflecting the lower $\eta/s$ required by the charged-hadron data (Fig.~\ref{fig:minijets}, right). These results suggest that electromagnetic probes may help constrain the minijet threshold $p^J_{\min}$ and $\eta/s$.

\subsection{Multiplicity scaling of direct photons}
\label{sec:prompt-baseline}
\begin{figure}[htb]
 \centering
 \includegraphics[width=0.90\linewidth]{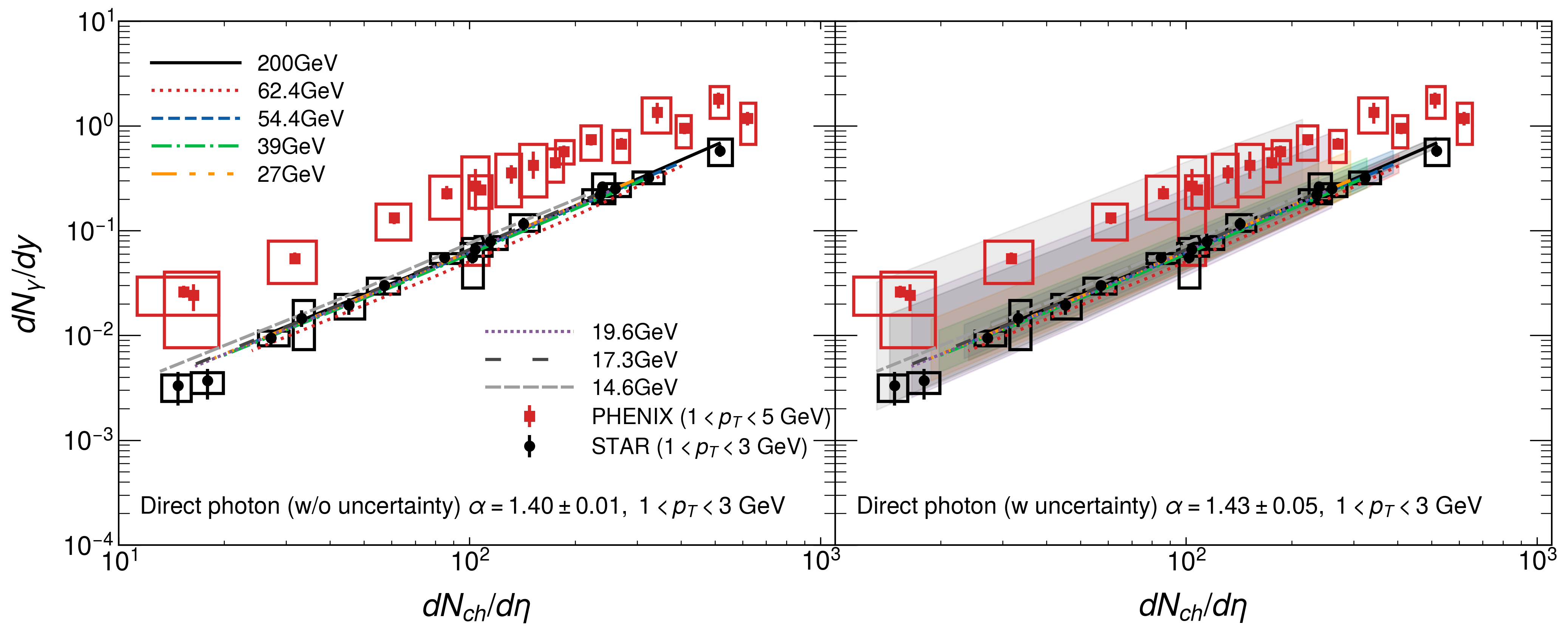}
 \caption{Integrated direct-photon yield versus charged-particle multiplicity in Au+Au collisions at $\sqrt{s_{NN}}=14.6$--$200$~GeV and Pb+Pb collisions at $17.3$~GeV~\cite{Wu:2025iix}, compared with STAR ($1<p_T<3$~GeV) and PHENIX ($1<p_T<5$~GeV) data~\cite{STAR:2026riz,PHENIX:2018for,PHENIX:2022rsx}. The calculations use $1<p_T<3$~GeV. Left: prompt-photon scales fixed at $Q=0.5p_T$. Right: including the theoretical uncertainty, dominated by the prompt-scale variation $0.5p_T\leq Q\leq2p_T$.}
 \label{fig:besphoton}
\end{figure}
The $p_T$-integrated direct-photon yield follows an approximately universal power law in the charged-particle multiplicity, $dN_\gamma/dy\propto(dN_{\mathrm{ch}}/d\eta)^\alpha$. The exponent $\alpha$ reflects how photon production grows with the size of the system. 
At a fixed collision energy, prompt-photon yields approximately scale with the number of binary collisions, $dN_\gamma^{\mathrm{prompt}}/dy\propto N_{\mathrm{binary}}$.
An empirical relation connects $N_{\mathrm{binary}}$ to the charged-particle multiplicity, $N_{\mathrm{binary}}\propto(dN_{\mathrm{ch}}/d\eta)^{1.25}$~\cite{PHENIX:2018for}.
Thermal-photon yields depend on the space-time volume and temperature evolution of the medium~\cite{Wu:2025iix}.
PHENIX first observed this scaling, with $\alpha\approx1.25$ \cite{PHENIX:2018for}. A later high-statistics PHENIX analysis with an updated decay-photon background found $\alpha\approx1.1$~\cite{PHENIX:2022rsx}. STAR has recently measured it across the RHIC-BES energies \cite{STAR:2026riz}. The STAR data show lower yields and a larger exponent, $\alpha=1.43\pm0.04\,(\mathrm{stat})\pm0.03\,(\mathrm{sys})$, in tension with the PHENIX results \cite{PHENIX:2018for,PHENIX:2022rsx}.

The same scaling has also been calculated within the iEBE-MUSIC framework~\cite{Wu:2025iix}, with parameters from a Bayesian calibration to RHIC-BES hadronic data, as shown in Fig.~\ref{fig:besphoton}. 
With the prompt-photon scale fixed at $Q=0.5p_T$, the sum of prompt and thermal photons gives $\alpha=1.40\pm0.01$, close to the STAR value, while the calculated yields lie below the PHENIX data (left panel). Once the scale is varied over $0.5p_T\leq Q\leq2p_T$, the uncertainty band becomes wide enough to cover both data sets (right panel). 
The main challenge is the uncertainty in the prompt-photon baseline in the integration range $1<p_T<3$~GeV, where non-perturbative effects in prompt-photon production are expected to be significant.
The present calculation uses NLO pQCD with nuclear parton distributions for nucleon--nucleon collisions, scaled by the number of binary collisions. As a result, the uncertainties of the perturbative calculation, such as the fragmentation-function uncertainty that becomes large in this soft region, propagate directly into the nucleus--nucleus baseline. Future measurements of low-$p_T$ direct photons in $p+p$ collisions at low collision energies would constrain this baseline, and allow a more accurate separation of the prompt and thermal contributions.

\subsection{Intermediate-mass dileptons as a QGP thermometer}
\label{sec:dilepton-thermometry}
\begin{figure}[t]
 \centering
 \includegraphics[width=0.49\linewidth]{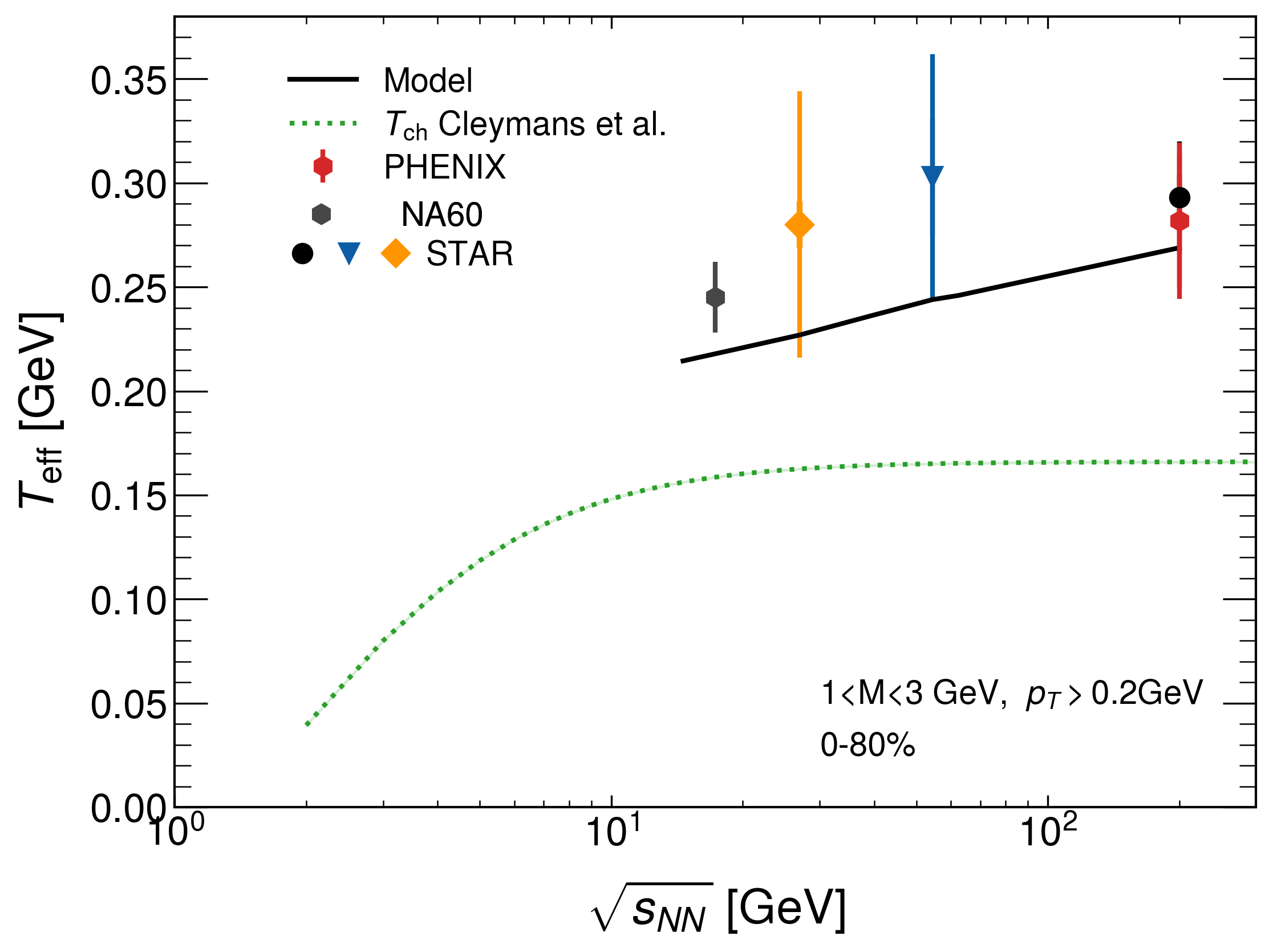}\hfill
 \includegraphics[width=0.49\linewidth]{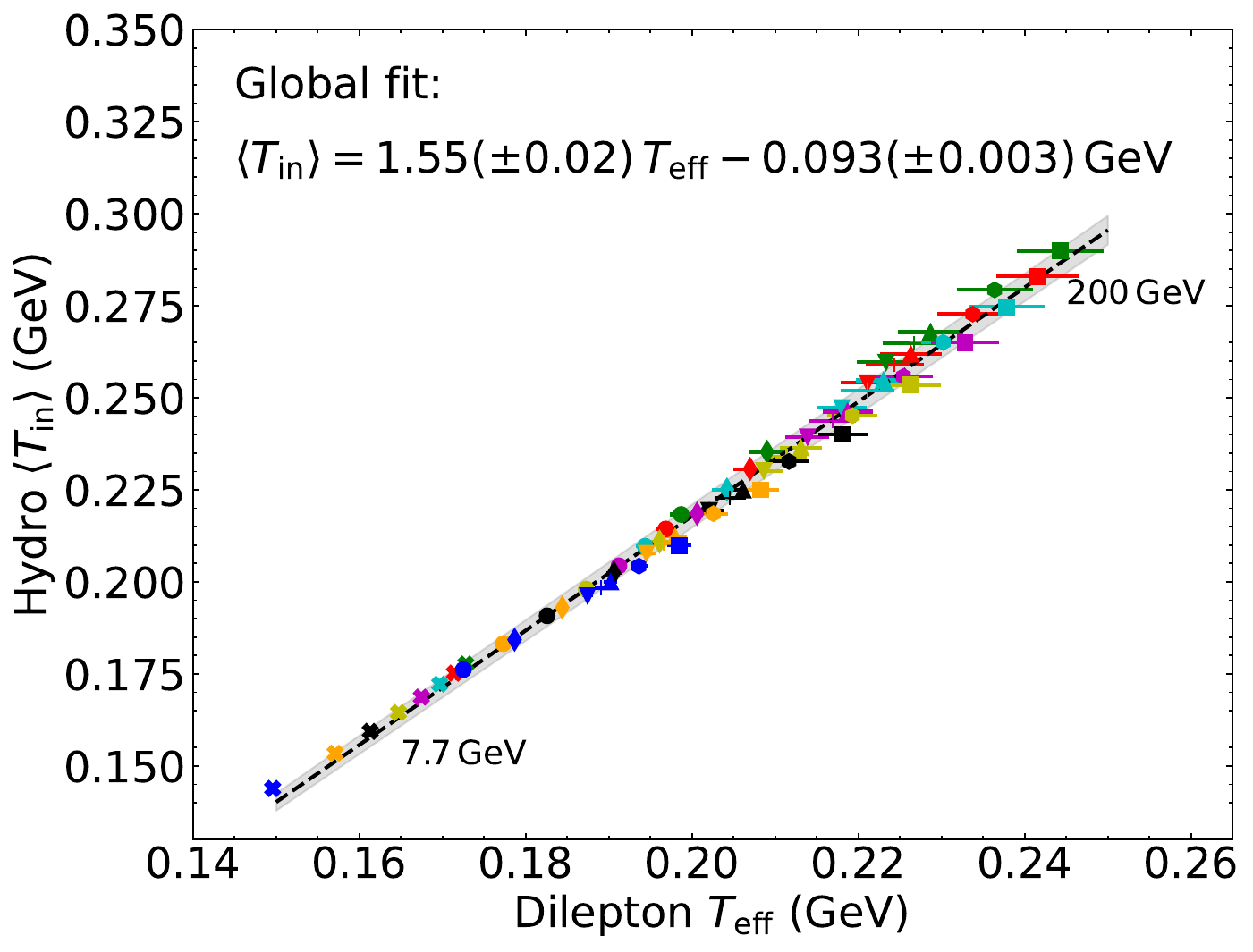}
 \caption{Left: Effective temperatures extracted from dilepton invariant-mass spectra in the IMR, compared with STAR, NA60, and PHENIX results and a chemical freeze-out reference~\cite{Wu:2025iix,STAR:2024bpc,NA60:2008dcb,Mitrankov:HP2026}. Right: initial mean hydrodynamic temperature versus the dilepton effective temperature across beam energies and centralities~\cite{Churchill:2023zkk}. Here $T_{\mathrm{eff}}$ denotes $T_{\ell\bar\ell}$.}
 \label{fig:thermometer}
\end{figure}
Thermal dileptons in the IMR, $1<M<3$~GeV, are commonly regarded as a thermometer of the QGP. For $M\gg T$ and within the Boltzmann approximation, an effective temperature $T_{\ell\bar\ell}$ can be extracted by fitting the IMR dilepton spectrum with
\begin{equation}
 \frac{\dd N_{\ell\bar\ell}}{\dd M\,\dd y}\propto(M T_{\ell\bar\ell})^{3/2}\exp\!\left(-\frac{M}{T_{\ell\bar\ell}}\right).
 \label{eq:slopes}
\end{equation}

The left panel of Fig.~\ref{fig:thermometer} shows the beam-energy dependence of $T_{\ell\bar\ell}$ calculated in Ref.~\cite{Wu:2025iix}, compared with the STAR, NA60, and PHENIX data \cite{STAR:2024bpc,NA60:2008dcb,Mitrankov:HP2026}. 
The calculated $T_{\ell\bar\ell}$ lies above the chemical freeze-out temperature and is consistent with the data within uncertainties. 
This indicates that IMR dileptons probe temperatures at earlier stages of the evolution, while hadron yields primarily reflect conditions at chemical freeze-out.
The model calculation also finds that $T_{\ell\bar\ell}$ increases with beam energy, reflecting the higher temperatures reached in the QGP at higher $\sqrt{s_{NN}}$.
This calculation uses QGP emission rates only.
Besides QGP radiation, the IMR contains thermal hadronic contributions and a background from correlated semileptonic decays of open heavy-flavor hadrons.
At higher collision energies, higher temperatures favor QGP radiation in the IMR, but heavy-flavor production also increases. Estimating the correlated decay background also requires accounting for the effects of heavy-quark energy loss~\cite{Zhang:2025kjr}. Improved vertexing with ALICE ITS3 is expected to help separate thermal dielectrons from the heavy-flavor background~\cite{Sonneveld:2026onb}.
At lower collision energies, heavy-quark production decreases, while the relative contribution of the hadronic multi-meson continuum to the thermal IMR yield can increase~\cite{vanHees:2007th,Wu:2026cih}.
A systematic reassessment of medium modifications of this continuum and their impact on IMR temperature extraction is warranted.

Note that the effective temperature $T_{\ell\bar\ell}$ is extracted from the space-time-integrated IMR dilepton spectrum and does not represent the temperature of the medium at a given time. 
In Ref.~\cite{Churchill:2023zkk}, a clear linear correlation between $T_{\ell\bar\ell}$ extracted from QGP dilepton spectra and the initial average temperature of the medium was established across beam energies and centralities (right panel). A similar correlation is found in recent SMASH--vHLLE hybrid calculations at $\sqrt{s_{NN}}=3.5$--$19.6$~GeV when the fluid is initialized at a fixed proper time~\cite{Goes-Hirayama:2025lhs}. The same study also showed that this linear mapping depends to some extent on how the fluid is initialized~\cite{Goes-Hirayama:2025lhs}. The treatment of hydrodynamic initialization is particularly important at low beam energies, where the long nuclear passing time makes the initial stage more complex. These correlations provide a new way to estimate the initial temperature of the QGP from measured dilepton spectra. In addition, the effects of a phase transition on IMR dilepton production have been studied; see Ref.~\cite{Goes-Hirayama:2026ueh} for details.

\subsection{Dilepton polarization}
\label{sec:polarization}
\begin{figure}[t]
 \centering
 \includegraphics[width=0.49\linewidth]{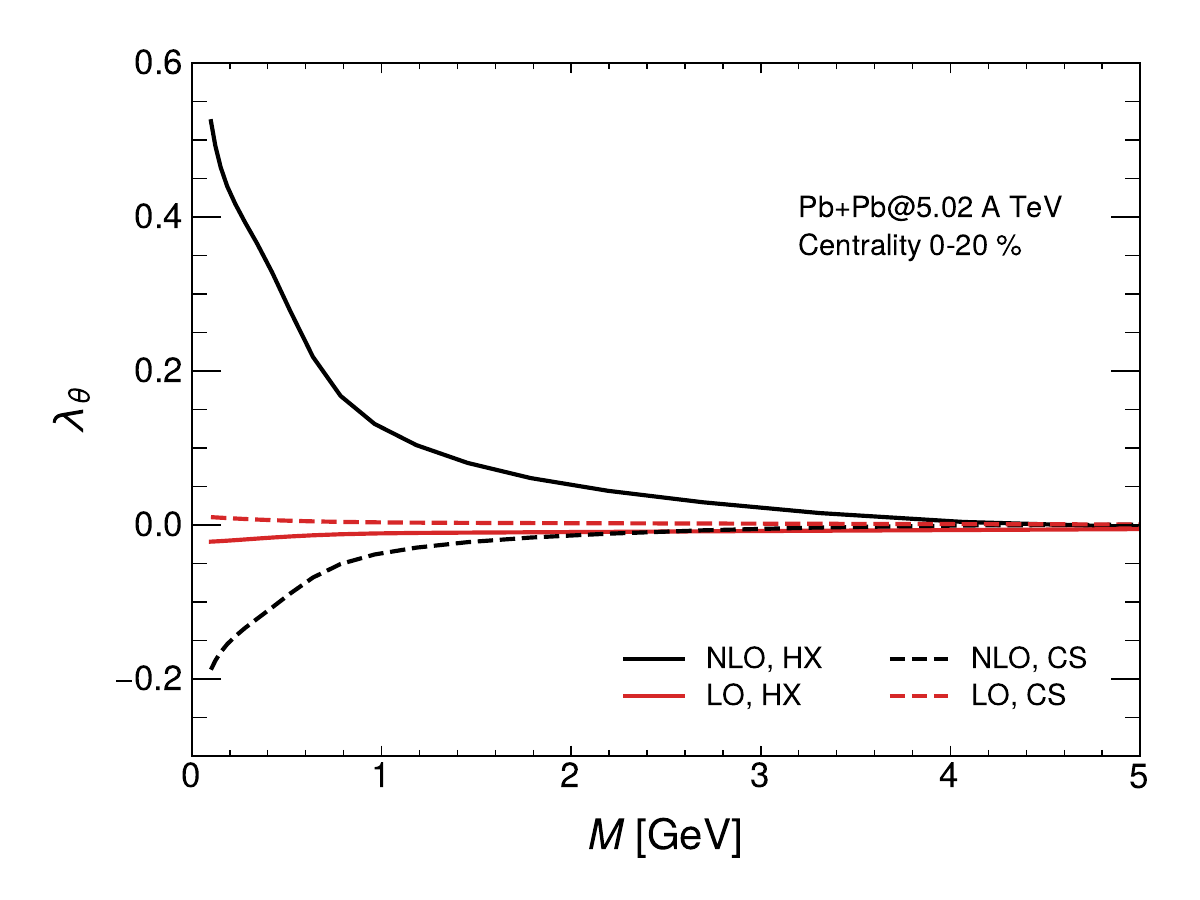}\hfill
 \includegraphics[width=0.49\linewidth]{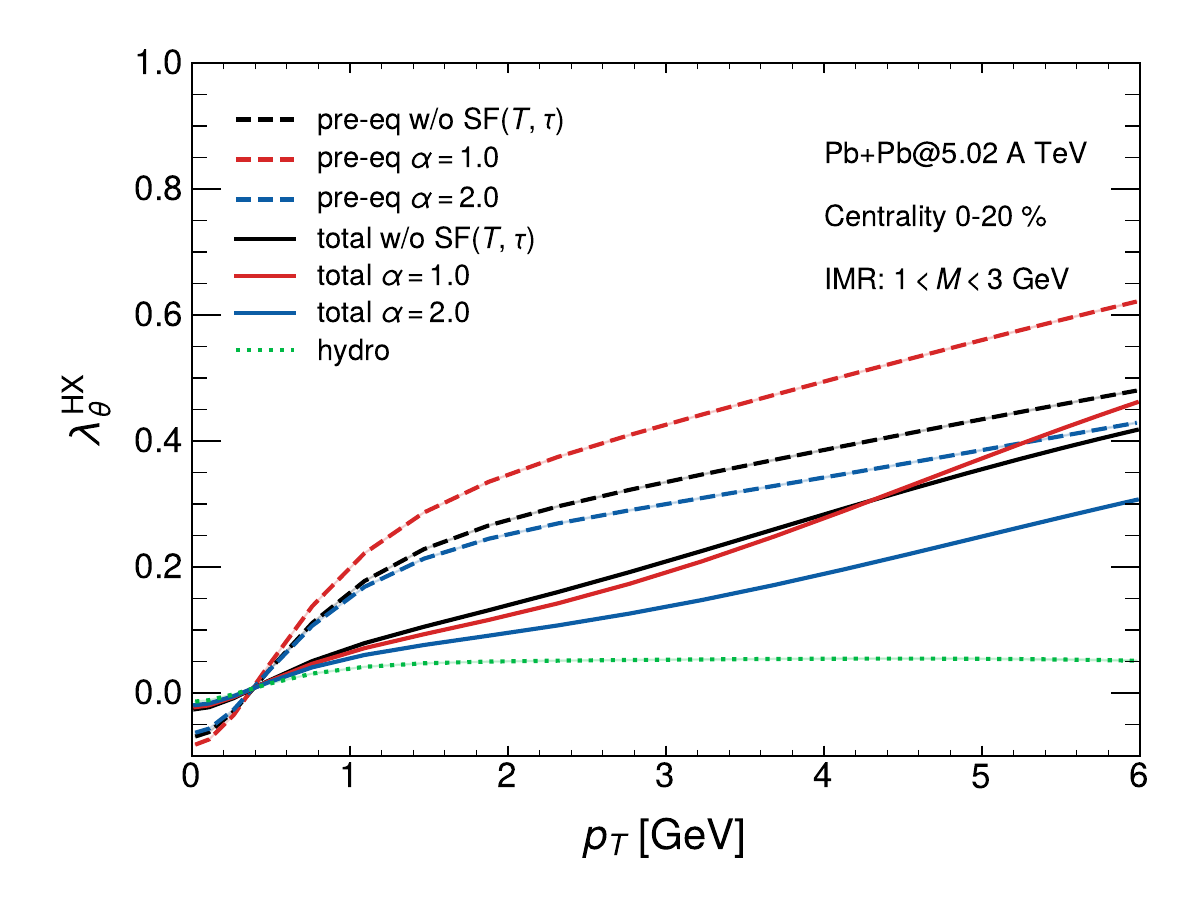}
 \caption{Thermal dilepton polarization in $0$--$20\%$ Pb+Pb collisions at $\sqrt{s_{NN}}=5.02$~TeV~\cite{Gao:2026vxs}. Left: $\lambda_\theta(M)$ with LO and NLO rates in the HX and CS frames. Right: $\lambda_\theta^{\mathrm{HX}}(p_T)$ for $1<M<3$~GeV with different pre-equilibrium quark-suppression prescriptions; dashed curves show pre-equilibrium dileptons, solid curves the total, and the dotted green curve the hydrodynamic stage alone.}
 \label{fig:polarization}
\end{figure}
Dilepton polarization has attracted increasing attention in recent years~\cite{Gao:2026vxs,Wu:2024vyc,Coquet:2023wjk,Speranza:2018osi,Seck:2023oyt,Wei:2024lah}. It can be measured from the angular distribution of the leptons in the virtual-photon rest frame,
\begin{equation}
 \frac{\dd N_{\ell\bar\ell}}{\dd^4K\,\dd\Omega_\ell}\propto
 1+\lambda_\theta\cos^2\theta_\ell
 +\lambda_\phi\sin^2\theta_\ell\cos2\phi_\ell
 +\lambda_{\theta\phi}\sin2\theta_\ell\cos\phi_\ell+\dots,
 \label{eq:polarization}
\end{equation}
where $\theta_\ell$ and $\phi_\ell$ are the polar and azimuthal angles of the positive lepton in the chosen polarization frame, and the coefficients $\lambda_\theta$, $\lambda_\phi$, and $\lambda_{\theta\phi}$ are frame dependent.
Two common choices are the helicity (HX) and Collins--Soper (CS) frames; see Refs.~\cite{Speranza:2018osi,Gao:2026vxs} for their definitions.

In the local rest frame of the fluid, the photon spectral function can be decomposed into transverse and longitudinal components with respect to the virtual-photon momentum, $\rho_V=2\rho_T+\rho_L$. 
The dilepton emission rate in Eq.~(\ref{eq:rates}) depends only on $\rho_V$ after integrating over the lepton angle. For a medium at rest and massless leptons, $\lambda_\theta^{\mathrm{HX}}=(\rho_T-\rho_L)/(\rho_T+\rho_L)$ measures the difference between the two components\footnote{For a static medium, $\lambda_\theta$ is the only non-vanishing coefficient in the HX frame.}.
 Thus, dilepton polarization provides information on the electromagnetic response of the medium that is complementary to the dilepton yield.

Refs.~\cite{Gao:2026vxs,Wu:2024vyc} found an interesting feature: in the HX frame, $\lambda_\theta$ of thermal dileptons is small and negative with LO rates, while with NLO rates it is positive and rises toward small $M$ (Fig.~\ref{fig:polarization}, left). 
This difference arises from the gluon-mediated processes included at NLO, which enhance transverse polarization at small $M$, while LO thermal $q\bar q$ annihilation favors longitudinal polarization.
The NLO rate recovers the real-photon limit as $M\to0$, where the longitudinal spectral function vanishes~\cite{Gao:2026vxs,Wu:2024vyc}.
Compared with the HX frame, $\lambda_\theta$ in the CS frame has the opposite sign and a smaller magnitude. For midrapidity dileptons from a static medium, the two are related by $\lambda_\theta^{\mathrm{CS}}=-\lambda_\theta^{\mathrm{HX}}/(2+\lambda_\theta^{\mathrm{HX}})$, while collective flow can lead to deviations from this relation; see Ref.~\cite{Gao:2026vxs} for a comprehensive study.

In the IMR, dilepton polarization is sensitive to the thermal and chemical equilibration of the plasma in the pre-equilibrium stage~\cite{Gao:2026vxs,Wu:2024vyc}. 
Quark abundance changes the relative contributions of different emission channels and the pre-equilibrium fraction of the total signal. The resulting differences in $\lambda_\theta^{\mathrm{HX}}(p_T)$ remain visible after adding the hydrodynamic contribution (right panel in Fig.~\ref{fig:polarization}).
In addition, the sensitivity of dilepton polarization to the momentum anisotropy of the early stage was shown with QCD kinetic theory in Ref.~\cite{Coquet:2023wjk}. 
Experimentally, dilepton polarization has been measured by NA60~\cite{NA60:2008iqj} at SPS and HADES at SIS energies~\cite{HADES:2011nqx}; for related theoretical calculations, see Ref.~\cite{Seck:2023oyt}.

\subsection{Other developments}
\label{sec:em-fields}
\label{sec:flowmeter}

In non-central collisions, the spectator charges produce strong electromagnetic fields, with $eB$ of order $m_\pi^2$ at early times. The effect of these fields on direct photons has been studied with event-by-event relativistic resistive magnetohydrodynamics, combined with electromagnetic-field-corrected photon rates~\cite{Benoit:HP2026}. 
This framework may help constrain the geometry of electromagnetic fields and the electrical conductivity of the QGP in future studies.

Besides the early temperature of the QGP, its early radial flow is another important quantity to extract. 
Ref.~\cite{Du:2025dot} proposed a new multimessenger approach to do so by combining blue-shifted thermal photon $p_T$ spectra with thermal dilepton invariant-mass spectra.
The extracted effective radial velocity correlates strongly with the space-time-averaged radial flow of the QGP before freeze-out. Together with the dilepton thermometer of Sec.~\ref{sec:dilepton-thermometry}, photons and dileptons could then provide information on both the temperature and the early radial expansion of the QGP. 
For related studies of dilepton thermometry and photon--dilepton radial-flow extraction, see Refs.~\cite{Du:2024pbd,Du:2026aux,Du:2026pvy}.

Beyond radial flow, STAR has recently reported a preliminary measurement of the thermal-dielectron $v_2$ in isobar collisions at $\sqrt{s_{NN}}=200$~GeV~\cite{Xiaowen:HP2026}. Measurements of dilepton $v_2$ in different invariant-mass windows can probe the development of anisotropic flow during the evolution of the medium~\cite{Wu:2026cih}.

\section{Summary and outlook}
Theoretical progress has been made on electromagnetic probes in recent years, from NLO emission rates to multistage simulations that include minijets, electromagnetic fields, and pre-equilibrium dynamics. 
Nevertheless, quantitative interpretation still requires control of the emission sources and collision dynamics. 
In particular, the direct-photon puzzle has not been resolved. For dileptons, extracting the QGP temperature requires assessing the hadronic contribution to the thermal spectrum and controlling uncertainties in nonthermal background subtraction.

The current Bayesian calibrations of multistage models have mostly been performed separately for soft-sector and hard-sector observables. The transport properties of the QGP at high temperature and high baryon density are still poorly constrained. Including photons and dileptons in future Bayesian analyses could improve these constraints through their sensitivity to the early evolution. More broadly, multimessenger studies combining photons and dileptons open a window on the temperature and radial flow of the early QGP, and even on how its anisotropic flow develops. Dilepton polarization provides complementary information on the pre-equilibrium dynamics of the plasma. With future experiments such as NA60+, CBM, and ALICE~3, heavy-ion physics is entering a golden era for multimessenger studies.

\acknowledgments
I am grateful to Han Gao, Gojko Vujanovic, Renan Góes-Hirayama, Greg Jackson, and Lipei Du for discussions and for valuable comments.
The author is supported in part by the Natural Sciences and Engineering Research Council of Canada  (NSERC) [SAPIN-2026-00047  and SAPIN-2024-00026], and in part by US National Science Foundation (NSF) under grant numbers OAC-2004571. I also acknowledge the use of OpenAI's ChatGPT to assist with language editing and improve the clarity of the manuscript.

\end{document}